\documentclass[sigplan,10pt]{acmart}
\setcopyright{none}
\acmConference[ATC '27]{ATC '27}{}{}
\acmDOI{}
\acmISBN{}
\usepackage{amsmath}
\makeatletter
\@ifpackageloaded{newtxmath}{}{\usepackage{amssymb}}
\makeatother
\usepackage{booktabs}
\usepackage{multirow}
\usepackage{tabularx}
\usepackage{array}
\usepackage{url}
\usepackage{enumitem}
\usepackage{tikz}
\usetikzlibrary{arrows.meta,positioning,shapes.geometric,fit,calc,backgrounds,shadings}

\definecolor{bblue}{HTML}{DAE8FC}
\definecolor{bblueb}{HTML}{6C8EBF}
\definecolor{borange}{HTML}{FFE6CC}
\definecolor{borangeb}{HTML}{D79B00}
\definecolor{bgreen}{HTML}{D5E8D4}
\definecolor{bgreenb}{HTML}{82B366}
\definecolor{byellow}{HTML}{FFF2CC}
\definecolor{byellowb}{HTML}{D6B656}
\definecolor{bpink}{HTML}{F8CECC}
\definecolor{bpinkb}{HTML}{B85450}
\definecolor{bred}{HTML}{CC1111}
\definecolor{bteal}{HTML}{147A74}
\definecolor{bnavy}{HTML}{2B5B84}

\newcommand{\parabf}[1]{\medskip\noindent\textbf{#1}}

\newcommand{\sys}{\texorpdfstring{\textsc{PassFlow}}{PassFlow}}

\newcounter{algctr}
\renewcommand{\thealgctr}{\arabic{algctr}}
\newcolumntype{Y}{>{\centering\arraybackslash}X}
\newcolumntype{L}{>{\raggedright\arraybackslash}X}

\begin{document}
\title{PassFlow: Serving Looped LMs One Pass at a Time}
\author{Ruiyang Ding}
\authornote{Ruiyang Ding and Zhicheng Xu contributed equally.}
\affiliation{\institution{University of Jinan}\city{Jinan}\country{China}}
\email{dys0re@stu.ujn.edu.cn}

\author{Zhicheng Xu}
\authornotemark[1]
\affiliation{\institution{Sun Yat-sen University}\city{Guangzhou}\country{China}}
\email{xuzhch27@mail2.sysu.edu.cn}

\author{Xianlong Lv}
\authornote{Xianlong Lv and Yuze Sun are the corresponding authors.}
\affiliation{\institution{University of Jinan}\city{Jinan}\country{China}}
\email{cse_lvxl@ujn.edu.cn}

\author{Yuze Sun}
\authornotemark[2]
\affiliation{\institution{Tsinghua University}\city{Beijing}\country{China}}
\email{syz23@mails.tsinghua.edu.cn}

\begin{abstract}
Looped Transformers can rival much larger models on selected benchmarks by applying a shared block of layers multiple times per token. Translating this parameter efficiency into efficient inference serving remains challenging. Although recurrent passes share weights, each pass may require a separate attention history. Existing parallelization strategies incur repeated communication across GPUs, while token-synchronous batching makes requests with fewer passes wait for those with more. We observe that the same weight sharing that enables depth recurrence also allows a server to distribute attention histories across GPUs and batch computations across different depths.

We present \sys{}, a distributed serving system that partitions the unrolled model by layer invocation and schedules one recurrent pass at a time. Each GPU retains the key-value cache it builds during prefill and batches ready passes locally during decoding. For four-pass Dory with a 256K prompt on eight NVIDIA H20 GPUs, \sys{} decodes $2.07\times$ as fast as elastic sequence parallelism with distributed caches, but takes 18.2\% longer to produce the first token. On a mixed-depth Dory workload, it reduces median per-token latency for two-pass requests by 83\% relative to token-synchronous batching padded to the maximum depth.

\end{abstract}
\maketitle
\emergencystretch=4em

\section{Introduction}
\label{sec:introduction}
Looped Transformers offer a way to scale inference compute without increasing model size. On SWE-bench Verified, for example, the developers of Inkling 2 Mini (26.4B parameters) and DeepSeek-V4-Pro (1.6T) report scores of 79.2\% and 80.6\%, respectively, under their own evaluation setups~\cite{thinkingmachines2026inkling,deepseek2026v4}. This parameter efficiency is particularly attractive for agents. An agent may append documents, tool outputs, and intermediate results to the same session over many turns. Even when a server can reuse the prefix, it must keep the corresponding key-value (KV) cache available to avoid recomputing it. Every byte saved on weights leaves more room for these long histories or for concurrent requests.

Looped language models (Loop LMs) such as Dory~\cite{fishman2026dory} refine each token's hidden representation by repeatedly applying a shared block of layers, the \emph{recurrent core}. We call each application a \emph{pass}. By choosing the number of passes before execution, a server can vary the compute budget across requests while reusing the same weights.

\begin{figure*}[t]
\centering
\resizebox{\textwidth}{!}{
\begin{tikzpicture}[
    y=.7873cm, font=\sffamily,
    >=Latex,
    io/.style={draw=black, line width=0.85pt, fill=white, rounded corners=2.5pt, minimum width=0.46cm, minimum height=1.8cm, font=\sffamily\footnotesize\bfseries},
    kvA/.style={draw=bblueb, line width=0.6pt, fill=bblue, rounded corners=1.2pt, minimum width=1.18cm, minimum height=0.32cm,inner ysep=.15pt, font=\sffamily\tiny\bfseries},
    kvB/.style={draw=bpinkb, line width=0.6pt, fill=bpink, rounded corners=1.2pt, minimum width=1.18cm, minimum height=0.32cm,inner ysep=.15pt, font=\sffamily\tiny\bfseries},
    gateS/.style={draw=borangeb, line width=0.7pt, fill=borange, rounded corners=2pt, minimum width=0.56cm, minimum height=0.50cm,inner sep=1pt, font=\sffamily\scriptsize\bfseries},
    gateF/.style={draw=borangeb, line width=0.75pt, fill=borange, rounded corners=2pt, minimum width=0.58cm, minimum height=.86cm, font=\sffamily\scriptsize\bfseries}
]

\begin{scope}[shift={(0.55, 6.35)}]
    \draw[draw=borangeb, line width=0.7pt, fill=borange, rounded corners=1.5pt] (0, -0.16) rectangle (0.55, 0.16);
    \node[anchor=west, font=\sffamily\scriptsize\bfseries] at (0.65, 0) {Core Gate ($\theta_c$)};

    \draw[draw=bblueb, line width=0.7pt, fill=bblue, rounded corners=1.2pt] (3.10, -0.16) rectangle (3.65, 0.16);
    \node[anchor=west, font=\sffamily\scriptsize\bfseries] at (3.75, 0) {Short KV};

    \draw[draw=bpinkb, line width=0.7pt, fill=bpink, rounded corners=1.2pt] (5.45, -0.16) rectangle (6.00, 0.16);
    \node[anchor=west, font=\sffamily\scriptsize\bfseries] at (6.10, 0) {Long KV};

    \draw[->, draw=bred, line width=1.3pt] (7.75, 0) -- (8.35, 0);
    \node[anchor=west, font=\sffamily\scriptsize\bfseries] at (8.45, 0) {Layer-Bound $h$};

    \draw[->, draw=bnavy, line width=1.3pt] (10.90, 0) -- (11.50, 0);
    \node[anchor=west, font=\sffamily\scriptsize\bfseries] at (11.60, 0) {Local $h_{\text{loc}}$};

    \draw[->, draw=bteal, line width=1.3pt] (13.40, 0) -- (14.00, 0);
    \node[anchor=west, font=\sffamily\scriptsize\bfseries] at (14.10, 0) {Sharded $(h_{\text{sh}}, c)$};
\end{scope}

\foreach \px/\pnum in {3.20/1, 6.50/2, 9.80/3, 13.10/4} {
    \node[draw=borangeb, fill=borange!75, rounded corners=3pt, line width=0.7pt, minimum width=2.55cm, minimum height=0.39cm,inner sep=1pt, font=\sffamily\scriptsize\bfseries]
        (hdr\pnum) at (\px, 5.55) {Pass $r{=}\pnum$};
}
\draw[->, draw=borangeb!90!black, line width=0.9pt] (hdr1.east) -- node[above=-1pt, font=\sffamily\tiny\bfseries]{$\circlearrowleft$} (hdr2.west);
\draw[->, draw=borangeb!90!black, line width=0.9pt] (hdr2.east) -- node[above=-1pt, font=\sffamily\tiny\bfseries]{$\circlearrowleft$} (hdr3.west);
\draw[->, draw=borangeb!90!black, line width=0.9pt] (hdr3.east) -- node[above=-1pt, font=\sffamily\tiny\bfseries]{$\circlearrowleft$} (hdr4.west);

\begin{scope}[shift={(0, 3.40)}]
    \draw[draw=bgreenb, line width=0.8pt, fill=bgreen, rounded corners=5pt] (0.85, 0.22) rectangle (14.95, 1.48);
    \draw[draw=bgreenb, line width=0.8pt, fill=bgreen, rounded corners=5pt] (0.85, -1.48) rectangle (14.95, -0.22);
    \node[font=\sffamily\scriptsize\bfseries, anchor=west] at (1.02, 0.85) {GPU 0};
    \node[font=\sffamily\scriptsize\bfseries, anchor=west] at (1.02, -0.85) {GPU 1};

    \draw[draw=bred!80, line width=0.95pt, densely dashed] (1.95, 0.0) -- (14.80, 0.0);

    \node[io] (xinT) at (0.0, 0.0) {$\mathbf{x}_{\text{in}}$};
    \node[io] (xoutT) at (15.70, 0.0) {$\mathbf{y}$};

    \foreach \px/\r in {3.20/1, 6.50/2, 9.80/3, 13.10/4} {
        \node[gateS] (ga\r) at (\px-0.72, 0.66) {$\theta_a$};
        \node[kvB] at (\px+0.36, 1.12) {KV$^{( \r )}$};

        \node[gateS] (gb\r) at (\px+0.52, -0.66) {$\theta_b$};
        \node[kvB] at (\px-0.52, -1.12) {KV$^{( \r )}$};
    }

    \draw[->, line width=0.9pt] (xinT.east) -- (0.85, 0.0);
    \draw[-{Latex[length=2.5mm,width=2.0mm]}, draw=bred, line width=1.45pt, rounded corners=2pt]
        (1.85, 0.66) -- (ga1.west) (ga1.east) -- (2.78, 0.66) -- (3.42, -0.66) -- (gb1.west)
        (gb1.east) -- (4.35, -0.66) -- (5.35, 0.66) -- (ga2.west)
        (ga2.east) -- (6.08, 0.66) -- (6.72, -0.66) -- (gb2.west)
        (gb2.east) -- (7.65, -0.66) -- (8.65, 0.66) -- (ga3.west)
        (ga3.east) -- (9.38, 0.66) -- (10.02, -0.66) -- (gb3.west)
        (gb3.east) -- (10.95, -0.66) -- (11.95, 0.66) -- (ga4.west)
        (ga4.east) -- (12.68, 0.66) -- (13.32, -0.66) -- (gb4.west)
        (gb4.east) -- (14.80, -0.66);
    \draw[->, line width=0.9pt] (14.95, 0.0) -- (xoutT.west);

    \foreach \hx in {3.10, 4.85, 6.40, 8.15, 9.70, 11.45, 13.00} {
        \filldraw[fill=white, draw=bred, line width=0.85pt] (\hx, 0.0) circle (0.093cm);
    }
\end{scope}

\foreach \ax in {4.85, 11.45} {
    \fill[bred!45] (\ax-0.14, 1.54) rectangle (\ax+0.14, 1.62);
    \fill[bred!70] (\ax-0.14, 1.40) rectangle (\ax+0.14, 1.50);
    \shade[top color=bred!80, bottom color=bred]
        (\ax-0.14, 1.36) -- (\ax+0.14, 1.36) -- (\ax+0.14, 1.18) -- (\ax+0.28, 1.18) -- (\ax, 0.86) -- (\ax-0.28, 1.18) -- (\ax-0.14, 1.18) -- cycle;
}

\begin{scope}[shift={(0, -0.95)}]
    \draw[draw=byellowb, line width=0.85pt, fill=byellow, rounded corners=5pt] (0.85, 0.24) rectangle (14.95, 1.64);
    \draw[draw=byellowb, line width=0.85pt, fill=byellow, rounded corners=5pt] (0.85, -1.64) rectangle (14.95, -0.24);
    \node[font=\sffamily\scriptsize\bfseries, anchor=west] at (1.02, 0.94) {GPU 0};
    \node[font=\sffamily\scriptsize\bfseries, anchor=west] at (1.02, -0.94) {GPU 1};

    \draw[draw=black!35, line width=0.65pt, dotted] (1.95, 0.0) -- (14.80, 0.0);

    \node[io] (xinB) at (0.0, 0.0) {$\mathbf{x}_{\text{in}}$};
    \node[io] (xoutB) at (15.70, 0.0) {$\mathbf{y}$};

    \draw[-{Latex[length=2.4mm,width=1.9mm]}, draw=bnavy, line width=1.4pt] (1.85, 1.14) -- (14.75, 1.14);
    \draw[-{Latex[length=2.4mm,width=1.9mm]}, draw=bnavy, line width=1.4pt] (1.85, -1.14) -- (14.75, -1.14);

    \draw[-{Latex[length=2.6mm,width=2.1mm]}, draw=bteal, line width=1.55pt, rounded corners=3pt]
        (1.85, 0.56) -- (7.72, 0.56) -- (8.58, -0.56) -- (14.75, -0.56);

    \foreach \px/\r in {3.20/1, 6.50/2, 9.80/3, 13.10/4} {
        \node[gateF] at (\px-0.68, 0.86) {$\theta_c$};
        \node[kvA] at (\px+0.36, 1.38) {KV$_{\text{S}}^{( \r )}$};

        \node[gateF] at (\px-0.68, -0.86) {$\theta_c$};
        \node[kvA] at (\px+0.36, -1.38) {KV$_{\text{S}}^{( \r )}$};
    }
    \node[kvB] at (3.56, 0.80) {KV$_{\text{L}}^{(1)}$};
    \node[kvB] at (6.86, 0.80) {KV$_{\text{L}}^{(2)}$};
    \node[kvB] at (10.16, -0.80) {KV$_{\text{L}}^{(3)}$};
    \node[kvB] at (13.46, -0.80) {KV$_{\text{L}}^{(4)}$};

    \draw[draw=bteal!85!black, line width=0.95pt, densely dashed] (8.15, -1.68) -- (8.15, 1.68);
    \filldraw[fill=white, draw=bteal, line width=0.9pt] (8.15, 0.0) circle (0.098cm);
    \node[font=\sffamily\tiny\bfseries, text=bteal!90!black, fill=white, inner sep=1pt, anchor=west] at (8.34, 0.0) {$(h,c)$};

    \draw[->, line width=0.9pt] (xinB.east) -- (0.85, 0.0);
    \draw[->, line width=0.9pt] (14.95, 0.0) -- (xoutB.west);
\end{scope}
\end{tikzpicture}}
\caption{Two placements for a four-pass core. Splitting the core across two GPUs makes each token cross the link seven times. With a copy of the core on each GPU, a request can stay local or cross once after its second pass. Both kinds of request can share a batch on either GPU when their passes are ready there.}
\label{fig:hero}
\end{figure*}
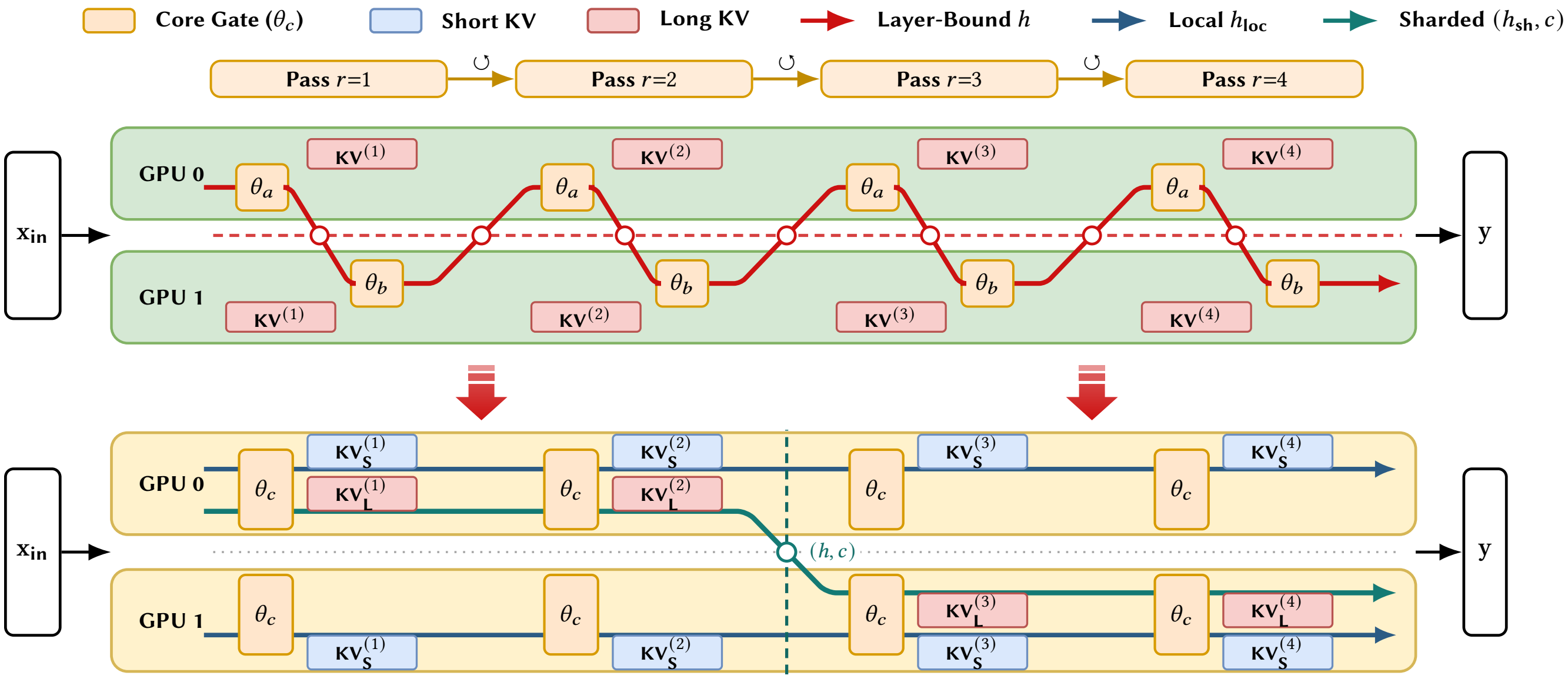

Yet sharing weights does not guarantee a small KV cache. With per-pass caching, each full-attention layer stores a separate history for every pass. Doubling both context length and pass count quadruples the recurrent core's full-attention cache. Data parallelism (DP) offers a natural throughput baseline when requests fit on a single GPU. Once a request exceeds that capacity, adding replicas cannot help because each replica must hold the entire history of its own requests.

Distributing a request across GPUs introduces new costs. Tensor and expert parallelism~\cite{shoeybi2019megatron,deepseekv3_2024} repeat collectives on every pass. On Dory, eight-way tensor parallelism also stores two copies of each of the four KV heads. With 64 concurrent 64K-token requests, it exhausts memory on eight H20 GPUs even though DP serves the same batch at 57.9\,GiB per GPU. A physical-layer pipeline~\cite{hwang2026revisitingpp} avoids these collectives but repeatedly sends activations through the same stages and concentrates KV state on the core stages.

Sequence sharding~\cite{liu2024ringattn,wu2024loongserve,bhatia2025helix} distributes this state but leaves the server with a choice after prefill. It can combine partial attention results at each layer during decoding or move the cache to one GPU. For a 256K-token prompt on Dory, our LoongServe-style baseline either performs 192 collectives per decode step or moves 23\,GiB of KV state before decoding.

The key to avoiding repeated transfers is to distinguish a layer from its uses. A \emph{visit} is one invocation of a layer in the unrolled model. For example, Dory has 36 physical attention layers, but four passes through its 20-layer core yield $8+4\times20+8=96$ visits. With per-pass caching, each visit owns a separate history even when several visits share the same weights.

We exploit this distinction in \textbf{depth-visit parallelism (DVP)}. DVP assigns consecutive visits to each GPU. A stage holds one copy of each layer it executes, regardless of how often it visits that layer. In Figure~\ref{fig:hero}, placing a copy of the core on each GPU allows the first GPU to execute passes 1 and 2 and the second to execute passes 3 and 4. The GPUs exchange the hidden state and any residual inputs needed by the next pass just once, after pass 2. During prefill, the stages process successive prompt chunks in parallel and write KV entries directly to the pages they will read during decoding.

We build \sys{} around DVP. Making this partitioning practical requires addressing three challenges.

\parabf{The cost of replicating weights.}
An extra copy of the core can consume more memory than partitioning the cache saves. The cost of a replica is fixed, whereas the memory saved by distributing full-attention histories grows with the prompt length and batch size. Moreover, visits that share cache pages must stay together. \sys{} chooses cuts that preserve these dependencies, loads only the layers each stage visits, and shards weights within a stage when a replica would leave too little space for KV state. In a mixture-of-experts (MoE) model, sharding only the experts in the prelude and coda can free memory without introducing expert exchanges inside the loop.

\parabf{Uneven work across depths.}
Every request visits the first pass, but only deep requests reach the last. Of the 64 requests in our mixed-depth Dory workload, 26 require two passes, 19 require four, and 19 require sixteen. With a static assignment, the busiest GPU executes $2.37\times$ the mean number of passes across GPUs. We exploit weight sharing a second time. Passes from different depths can share a batch when their histories are local. With \emph{pass-fungible execution}, the first pass of one request's next token can share a matrix multiplication with the fourth pass of another request's current token. Each row still attends to its own history. This lets shallow requests advance without waiting for the deepest request to finish.

\parabf{When to distribute a request.}
A uniform partition forces even short requests to pay for transfers. \sys{} uses \emph{Soft-Cut} to admit a request locally when its state fits and split it across GPUs when no single GPU has enough free pages. The decision precedes prefill, so the split requires no migration of existing cache pages. Both kinds of request can share a batch.

We evaluate \sys{} on eight H20 GPUs using Dory, IFM-LoopedLM-MoE (IFM), Inkling 2 Mini, and two synthetic MoE configurations. On Dory at 256K context and $R=4$, \sys{} reduces per-token decode time from 78.1 to 37.7\,ms relative to in-place sequence sharding. With prefill chunks tuned separately, time to first token increases from 28.4 to 33.6\,s. For 64 concurrent 16K requests on IFM, partitioning visits raises throughput from 650 to 1,449 tokens/s ($2.23\times$) relative to Spatial-PP. On a synthetic 300B MoE, \sys{} serves four concurrent 256K requests at 78.8\,GiB per GPU where seven other configurations exhaust memory. 

In a mixed-depth Dory workload, median per-token latency for two-pass requests falls from 223.8 to 38.1\,ms compared with token-synchronous batching padded to sixteen passes. In two 80-request replays, Soft-Cut reduces admission stalls from 234 to 96 and from 327 to 187 relative to DP with shortest-remaining-processing-time ordering (DP-SRPT). Median per-token latency increases in both replays. Soft-Cut meets the latency objectives for 69 and 48 requests, respectively, compared with 69 in each replay for DP-SRPT.

In summary, we make three contributions:
\begin{itemize}[leftmargin=*]
\item We introduce DVP and show how to partition the unrolled computation while preserving the locality of shared state across passes and across prefill and decoding.
\item We develop pass-fungible execution and Soft-Cut to let local and distributed requests share weight accesses without synchronizing at token boundaries.
\item We implement \sys{} and quantify the trade-offs between weight replication, communication, and latency across dense and sparse models, context lengths up to 288K, and three interconnect profiles evaluated on one NVSwitch server.
\end{itemize}

\section{Background and Motivation}
\label{sec:background}

\subsection{Looped Transformer Architecture}
\label{subsec:loop_process}

Dory, SenseNova-Loop, Inkling 2 Mini, and GLM-5.4 share a three-block architecture~\cite{fishman2026dory,sensenova2026loop,thinkingmachines2026inkling,glm54_2026}. A \emph{prelude} maps input embeddings to hidden states, the \emph{recurrent core} refines them over $R$ passes, and a \emph{coda} produces the output. With $L_{\text{pre}}$, $L_c$, and $L_{\text{coda}}$ layers in these blocks, respectively, each token requires $L_{\text{pre}}+RL_c+L_{\text{coda}}$ layer visits.

Successive visits to a recurrent layer use the same projection matrices but receive different hidden states. Under per-pass caching, a query at pass $r$ attends to keys and values from pass $r$ of earlier tokens. Each full-attention layer in the core thus stores $RS$ KV entries for a sequence of length $S$, compared with $S$ in the prelude or coda.

Dory also supports retaining only the last pass's KV entries, which changes what earlier passes attend to~\cite{fishman2026dory}. We study per-pass caching and preserve any cross-pass sharing specified by the model.

\subsection{Parallelizing Loop LM Inference}
\label{subsec:existing_systems}

Data parallelism avoids communication while each request fits on one GPU. Beyond that limit, a server must distribute the request. How it does so determines which costs recur on every pass.

\begin{figure}[t]
\centering
\includegraphics[width=\columnwidth]{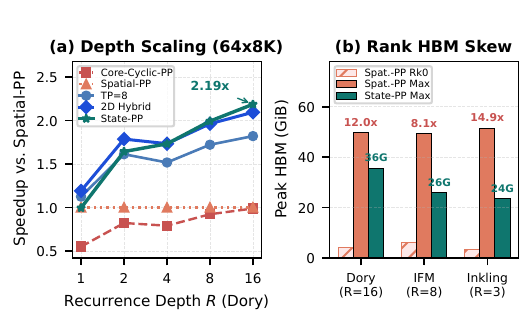}
\caption{Pipeline placement on eight H20 GPUs. (a) Decode throughput relative to physical-layer pipelining (Spatial-PP) on Dory. (b) Peak memory on GPU~0 and the GPU with the highest memory use under Spatial-PP, alongside the peak for visit-based placement (State-PP).}
\label{fig:motivation}
\end{figure}

\parabf{Splitting layers or sequences.}
Tensor and expert parallelism~\cite{shoeybi2019megatron,deepseekv3_2024} repeat the collectives of each sharded layer $R$ times in the core. When GPUs outnumber KV heads, head-wise tensor parallelism also replicates KV entries. Sequence parallelism~\cite{wu2024loongserve,bhatia2025helix} distributes each history across GPUs during prefill. Decoding then requires combining partial attention results at each distributed visit or gathering the histories before decoding begins. Each additional pass increases the cost of either choice.

\parabf{Splitting the stack.}
A pipeline that assigns each physical layer to one GPU keeps attention local. Yet a core layer now accounts for $R$ times the work and cache of an otherwise identical prelude layer. Under physical-layer partitioning, the most heavily loaded GPU uses $8.1$--$14.9\times$ as much memory as GPU~0 across three models (Figure~\ref{fig:motivation}b). Spreading the core across $D$ stages balances this work, but each pass except the last sends activations back to the first stage. A token thus crosses $RD-1$ stage boundaries within the core.

\subsection{Opportunities and Challenges}
\label{subsec:motivations}

\parabf{Placing visits independently.}
With per-pass caching, a GPU can hold one copy of the core and store only the histories of the passes it executes. Splitting $R$ passes into $D$ contiguous groups reduces transfers within the core to $D-1$ for $D\leq R$. On Dory at $R=16$, this placement (State-PP) delivers $2.19\times$ the throughput of physical-layer pipelining (Figure~\ref{fig:motivation}a). The challenge is deciding when the cache space freed on each GPU justifies an extra copy of the weights. The cost of that copy is fixed, while the space saved grows with context length and concurrency.

\parabf{Batching across passes.}
Assigning each group to a fixed GPU creates another problem. Every request reaches the first pass, but only deep requests reach the last. In our mixed-depth workload, the busiest GPU executes $2.37\times$ the average number of passes. Yet the first pass of one request and the fourth of another use the same weights and can share a matrix multiplication. Each still needs its own attention history. The scheduler must therefore balance work across GPUs while keeping each pass on the GPU that holds its KV entries.

\section{\sys{} Overview}
\label{sec:overview}

Looped Transformers exhibit a fundamental asymmetry between computation and state. Each pass through the recurrent core applies the same set of weights but maintains its own attention history. In a conventional Transformer, placing a layer on a GPU determines both the computation it performs and the attention state it maintains. In a looped Transformer, a single copy of the recurrent core can serve multiple logical depths, each with a distinct attention history. \sys{} exploits this property twice, first to distribute attention state across GPUs and then to schedule computation across depths.

\subsection{Distributing State Across Depths}

Consider a request whose attention state exceeds the memory capacity of a single GPU. With a copy of the recurrent core on each of two GPUs, \sys{} assigns the first half of the passes to one GPU and the remaining passes to the other. Each GPU maintains only the attention histories of its assigned passes and reuses the same weights throughout their execution. A token crosses the device boundary only once within the recurrent core, regardless of the number of passes.

\sys{} generalizes this placement through \emph{Depth-Visit Parallelism} (DVP). We refer to each invocation of a physical layer at a particular logical depth as a \emph{visit}. DVP partitions the sequence of visits across GPUs, allowing multiple visits to share a local copy of their weights. The resulting placement distributes attention state along logical depth while preserving the execution order of the original model. The same placement persists throughout prefill and decoding, eliminating the need to migrate attention histories between the two phases.

The effectiveness of DVP depends on the trade-off between weight replication and state distribution. Replicating the recurrent core incurs a fixed memory cost, whereas the memory savings from distributing attention histories grow with context length and concurrency. For larger models, the replicated weights may themselves consume much of the available memory. \sys{} therefore combines visit partitioning with selective weight sharding, accommodating models with different parameter footprints and attention architectures. Section~\ref{sec:design:mechanism} describes how \sys{} constructs these placements and controls their memory and communication costs.

\subsection{Sharing Computation Across Depths}

Replicating the recurrent core to distribute attention state creates a further opportunity. GPUs equipped with the same recurrent core can execute passes at any depth. Consequently, the assignment of passes to GPUs need not be identical across requests.

Consider two requests requiring two passes each and a third requiring four. A fixed cut after pass two assigns six passes to the first GPU and two to the second for every token generated by each request. Instead, \sys{} can place one shallow request on each GPU and split the deep request evenly between them. Both GPUs now execute four passes, and only the deep request crosses a device boundary within the core.

This flexibility extends to batching. On the second GPU, the local request may be ready for its first pass when the deep request reaches its fourth. Both invoke the same core. \sys{} batches their computation together, directing each row to its corresponding attention history. We call this property \emph{pass fungibility}. It allows requests at different logical depths to make progress together without synchronizing at token boundaries.

\sys{} exploits pass fungibility through request-specific state placement and pass-level scheduling. At admission, \sys{} determines whether to keep a request local or distribute its passes across GPUs according to available memory and planned computational load. During execution, each GPU batches ready passes whose attention histories reside locally. Section~\ref{sec:design:algorithm} describes how \sys{} coordinates these decisions and efficiently executes batches with changing pass compositions.

\subsection{From Placement to Execution}

Three decisions determine how a request runs. They differ in how long they remain in effect.

\parabf{Deployment.}
The weight layout determines which workers can execute each visit. A worker can be a single GPU or a group that jointly executes a layer. For example, a stage that holds only the first half of the core can execute that half on any pass, but cannot finish a pass by itself. A GPU with the entire core can execute any complete pass. This distinction determines how much freedom remains at admission.

\parabf{Admission.}
Given a request's target depth and context budget, \sys{} assigns each visit to a worker with the required weights and sufficient cache space. A fixed pipeline supplies the same assignment for every request. With replicated cores, \sys{} can choose a different route for each request. In either case, prefill establishes the histories on the workers that will extend them during decoding. A request keeps its route until completion.

\parabf{Execution.}
The route fixes where each pass runs. Its batch companions can change at every step. While the deep request runs on the first GPU, the second can advance its local request. When the activation arrives, the second GPU already holds the deep request's history for pass three. It can immediately batch that pass with the next ready pass of the local request.


\section{Depth-Visit Parallelism}
\label{sec:design:mechanism}

The choice of where to cut a looped Transformer trades communication for memory. Cutting the physical core makes each pass cross the cut. Cutting between passes lets a token cross only once, but requires a copy of the core on both sides. \sys{} controls these costs by partitioning the sequence of visits and choosing how to store the weights each partition needs.

\subsection{Partitioning along Logical Depth}
\label{subsec:state_pp}

\parabf{From visits to stages.}
Consider IFM, with eight prelude layers, twelve core layers executed eight times, and eight coda layers. Assigning one physical layer to a GPU can give it either one or eight attention histories per request. Unrolling the model exposes 112 visits, each with one history. On eight GPUs, \sys{} assigns 14 consecutive visits to each stage. The first stage executes the prelude and the first six core layers. The next stage finishes the first pass and executes eight layers of the second. Its 14 visits use only twelve distinct sets of weights.

We call this pipeline \emph{State-PP}. For $D$ stages, it divides the visit sequence into $D$ contiguous intervals of nearly equal length. A stage may start or end inside a pass. Each stage loads only the physical layers its interval references, with the embedding table on the first stage and the output head on the last. Within a stage, repeated visits reuse the same weight tensors.

\parabf{Accounting for memory.}
Let $\Phi_s$ be the set of distinct physical layers referenced by stage $s$ and $\mathcal H_s$ the set of distinct histories it owns. For a single GPU per stage, the memory required is
\begin{equation}
 M_s = \sum_{\ell\in\Phi_s} W_\ell
       + \sum_{h\in\mathcal H_s} K_h + \Omega_s ,
 \label{eq:stage_memory}
\end{equation}
where $W_\ell$ is the size of layer $\ell$'s weights, $K_h$ is the allocated size of history $h$ across requests, and $\Omega_s$ covers workspace and other resident tensors. Adding a visit to a layer already present on a stage incurs only the additional state cost. Equal visit counts balance this cost for uniform full attention. Sliding windows cap the size of some histories, so stages with the same visit count can still differ in memory use.

To see when replication pays off, consider the GPU with the largest state allocation under a physical partition. Suppose a new cut adds $W$ bytes of weights to this GPU and removes $n$ full-attention histories. At $b$ requests of length $S$ and $u$ bytes per cached token per history, the cut frees $nbSu-W$ bytes on that GPU, ignoring page rounding and workspace changes. Doubling $S$ doubles the state savings while leaving $W$ unchanged. For a sliding window of width $w$, the savings stop growing once $S$ reaches $w$. The receiving GPU must also have room for the displaced histories.

\parabf{Preserving locality.}
The models we evaluate maintain separate pages for each visit. If a model shares pages across visits~\cite{glm54_2026}, a legal cut must keep all users of those pages together. For example, sharing between visits 2 and 5 rules out cuts after visits 2, 3, and 4. Such constraints can preclude an even split.

Each stage forwards the hidden state and any additional tensors needed downstream, such as the prelude output reused by Dory's core. The KV pages stay on their owner. A microbatch crosses $D-1$ forward boundaries regardless of $R$. After sampling, the last stage returns the token IDs to the first stage for the next step.

\parabf{What crosses a cut.}
The number of boundaries alone does not determine the volume of communication. A cut inside a residual computation must preserve every value that a later layer will read. For example, forwarding only the current hidden vector would lose the input that Dory injects again on subsequent passes. \sys{} packs that input with the hidden vector into one buffer. Attention over earlier residuals can require several such vectors.

Let $a_s$ denote the bytes of intermediate values per token at boundary $s$. Forwarding a chunk of $C$ tokens across all stages transfers $C\sum_{s=1}^{D-1}a_s$ bytes. During decoding, a single new token incurs $\sum_s a_s$ bytes, independent of the length of its cached prefix. This distinction matters for long contexts. Doubling the prefix can double the local attention work without increasing the activation traffic for the next token.

\subsection{Keeping State Local across Prefill and Decode}
\label{subsec:depth_lifecycle}

A long prompt gives the pipeline only one request to work on. \sys{} exposes parallelism within that request by dividing the prompt into chunks. Stage $s$ can start chunk $m$ once it has received its input from stage $s-1$ and finished chunk $m-1$ locally. The first dependency supplies the activations. The second ensures that each visit can attend to the entire preceding prefix allowed by its attention mask.

As a chunk advances, each stage writes its KV entries directly to the pages it will read during decoding. This includes the coda on models with coda attention. Even when only the final prompt position produces logits, skipping the coda on earlier chunks would leave holes in its history.

Once the last chunk leaves the pipeline, decoding uses the same visit intervals. Each attention operation has its history locally, eliminating both a cache transfer at the phase boundary and a reduction over sequence partitions during decoding. The trade-off is pipeline fill and drain time. For $M$ chunks and $D$ equally fast stages, the pipeline takes $M+D-1$ chunk times in the absence of communication. Smaller chunks reduce the fraction of time spent filling and draining the pipeline, but increase the number of transfers and reduce the work available to each kernel. We sweep chunk size in Section~\ref{subsec:eval_lifecycle}.

\subsection{Controlling Weight Replication}
\label{subsec:hybrid_asym}

Once a stage spans a complete core pass, it holds every core layer. Splitting the histories further may still leave a full copy of the core on each GPU. \sys{} offers two ways to reduce the weight term in Equation~\ref{eq:stage_memory}.

\parabf{Sharding within a stage (2D Hybrid).}
\sys{} organizes $P$ GPUs into $D$ stages of $T=P/D$ GPUs each. State-PP partitions visits across stages. Within a stage, tensor parallelism shards dense layers, or expert parallelism distributes MoE experts. For grouped-query attention, choosing a tensor parallel degree that divides the number of KV heads avoids replicating KV heads within the group.

For example, our 300B MoE has 120 visits and twelve core layers. Eight independent stages would each execute 15 visits, enough for an interior stage to require the entire core. With two stages of four GPUs, each stage executes 60 visits but each GPU stores only a quarter of its experts. This exchanges more visits per stage and communication within the group for a smaller weight footprint per GPU.

\parabf{Sharding by execution frequency (Asym-Core).}
When the core fits locally, the placement of the remaining weights matters. IFM has 16 expert layers in the prelude and coda combined, compared with twelve in the core. Sharding a boundary layer incurs expert dispatch and combination once per token. Sharding a core layer incurs them eight times. Asym-Core shards only the prelude and coda experts across GPUs. On eight GPUs this frees seven eighths of the boundary expert weights per GPU on average while keeping all eight core passes local.

\subsection{Choosing a Placement}

For each layout, we evaluate Equation~\ref{eq:stage_memory} per GPU using the weights and histories resident after sharding. The smallest remaining memory margin determines whether the target batch fits. An idle coda stage cannot offset a deficit on a core stage.

\parabf{Weights limit capacity.}
If a full core leaves insufficient room even for the histories of a single stage, splitting the batch across more replicas cannot make that stage fit. Increasing the group size in 2D Hybrid reduces the sharded weight term. With a fixed GPU count, however, it also reduces the number of stages and assigns more visits to each. The two terms must be evaluated together.

\parabf{Histories limit capacity.}
If the core fits but the target histories do not, State-PP can distribute them across more stages. An MoE deployment close to fitting locally has another option. Sharding just the boundary experts can free enough space to keep an entire request local. This avoids a transfer inside the core, at the cost of expert exchanges at the boundaries.

Feasibility alone does not predict throughput. If an entire replica and its share of requests fit on one GPU, data parallelism can avoid pipeline communication altogether. Both replication and Asym-Core also leave each GPU able to execute any pass, a property we use to serve requests of different depths.


\section{Pass-Fungible Execution}
\label{sec:design:algorithm}

With mixed recurrence depths, a batch has two potential sources of delay. A common token boundary makes a two-pass request wait for a sixteen-pass request. A fixed pipeline allows the shallow request to exit early but concentrates work on the first stages. \sys{} addresses the first problem by scheduling individual passes and the second by choosing their owners separately for each request.

\subsection{Batching across Logical Depths}
\label{subsec:pass_fungible}

On the second GPU in Section~\ref{sec:overview}, the first pass of a shallow request and the fourth pass of a deep request share the same projections. The GPU can stack their hidden states into a single matrix while keeping attention histories separate.

At each scheduling step, or \emph{pass tick}, a decoding request $i$ has a current pass $r_i$ and a target depth $R_i$. GPU $g$ forms a batch from the ready passes it owns:
\[
 \mathcal B_g = \{(i,r_i) \mid \mathrm{ready}(i,r_i)
                 \land \mathrm{owner}(i,r_i)=g\}.
\]
A pass becomes ready when its input is available, including any activation arriving from another GPU. Each row carries its own token position and page table for $(i,r_i)$. The GPU executes one core pass for the batch. At core layer $\ell$, the two rows above append to their respective histories for $(\ell,1)$ and $(\ell,4)$.

Rows that reach $R_i$ proceed to the coda and sampling. The others advance to their next pass. A request can thus start a new token while another is still refining its previous one.

This requires equivalent core operators at the participating workers. A replicated core satisfies this condition. With expert parallelism across the core, workers must also coordinate expert exchanges, even when a worker has no local rows. A State-PP stage holding only part of the core cannot execute arbitrary passes.

\parabf{Preserving dependencies.}
Within a token, the scheduler advances the pass cursor only after the preceding pass completes. Across tokens, it waits for the request's own coda and sampling before starting the next token. Thus each visit reads the same prefix and appends positions in the same order as in isolation, even as its batch companions change.

\parabf{Crossing a segment boundary.}
At the end of a tick, the distributed workers group outgoing activations by destination and post the corresponding sends and receives together. They complete the transfers before using the received rows in the next tick. When a request finishes its last pass on a different GPU from its first, the last GPU sends the sampled token ID back to the first. Workers still synchronize for these exchanges. What disappears is the requirement that every request finish a token before any request starts another.

\subsection{Request-Specific State Placement}
\label{subsec:pass_chain}

Batching ready passes cannot relieve an overloaded GPU once it owns their histories. \sys{} therefore assigns each request a sequence of GPUs before prefill. Each GPU owns a contiguous segment of passes, with the prelude on the first GPU and the coda on the last. This sequence, called a \emph{PassChain}, fixes the route for every token of the request.

For a chain of length $k$, segment $j$ ends after pass $\lfloor jR_i/k\rfloor$, for $j=1,\ldots,k$. The planner tries allowed chain lengths in increasing order. It accounts for the prelude and coda when sizing the first and last segments.

For each segment it filters out GPUs already used in the chain or lacking enough pages. It prefers a lightly loaded first GPU. For later segments it first favors high-bandwidth links to the preceding GPU, breaking ties by load and then free pages. If a segment cannot be placed, the planner tries the next length.

The load estimate counts completed passes plus work assigned to active requests. A segment of $q$ passes adds $q$ planned passes per expected output token. This estimate captures differences in depth but can understate the cost of attention over longer contexts.

For example, a four-pass request expected to generate 32 tokens adds 128 planned passes if placed locally, or 64 to each GPU in a two-segment chain. The planner charges this work when it admits the request, before any of its passes have run. Otherwise, a burst of arrivals could all select the same idle GPU. On completion the planner removes the reservation and retains the count of executed passes. The estimate guides placement only at admission. A later change in load never causes an active request's pages to move.

\subsection{Online Admission with Soft-Cut}
\label{subsec:spill_scheduler}

Balancing pass counts can leave free pages scattered across GPUs. The cluster may have enough space for a request even when no GPU can hold it alone. Splitting every request in anticipation of this condition would charge even short requests a transfer per token. \emph{Soft-Cut} uses a more restrictive placement policy. It tries one GPU first and considers a pair only if local admission fails.

\medskip\noindent
\begin{minipage}{\linewidth}
\refstepcounter{algctr}\label{alg:planner}
\small\setlength{\topsep}{3pt}
\hrule\smallskip
\textbf{Algorithm \thealgctr\quad Soft-Cut admission ($R_i\ge 2$)}\par
\smallskip\hrule\smallskip
\begin{tabbing}
\quad\=\quad\=\kill
$F_g \gets$ free pages on GPU $g$ for each $g$\\
$C \gets \{g \mid F_g \ge \mathrm{pages}(i)\}$\\
\textbf{if} $C\ne\emptyset$ \textbf{then}\\
\> \textbf{return} reserve $i$ on $\arg\min_{g\in C} F_g$\\
$(a,b) \gets$ split $i$ after pass $\lfloor R_i/2\rfloor$\\
$P \gets \{(g,h)\mid g\ne h,\ F_g\ge\mathrm{pages}(a),$\\
\>\> $F_h\ge\mathrm{pages}(b)\}$\\
\textbf{if} $P=\emptyset$ \textbf{then return} defer $i$\\
$(g,h) \gets \arg\max_{(g,h)\in P}(\mathrm{linkClass}_{gh},\min(F_g,F_h))$\\
\textbf{return} reserve $a$ on $g$ and $b$ on $h$
\end{tabbing}
\hrule
\end{minipage}
\par\smallskip

Algorithm~\ref{alg:planner} runs before prefill for requests with at least two passes. In our online experiment the server orders requests by increasing total length, using prompt and output lengths from the trace. Local admission uses best fit to preserve larger free pools. For a split, the two segments can require different page counts because they include different boundary layers. The server ranks feasible pairs by link bandwidth rounded to the nearest 20\,GB/s, breaking ties in favor of the larger minimum free page count. It defers a request if neither placement fits and continues checking the queue.

Only the new request is split. Existing histories stay in place, and the split request writes each history directly to its owner during prefill. The extra activation transfer can increase per-token latency for a split request. Its benefit is earlier admission when free memory is scattered across GPUs.

For example, suppose two GPUs have 60 and 40 free pages, and a new request needs 90. A split requiring 55 and 35 pages succeeds in that order. A split requiring 45 pages on each GPU fails despite the same total demand. Soft-Cut checks both orderings of each pair, but fixes the cut at the middle of the core passes. With $P$ GPUs it examines at most $P(P-1)$ ordered pairs after the local check. A stall therefore means that no placement under this policy fits. A different cut or a longer chain might still succeed.

\subsection{Reusing a Single Pass with PassGraph}
\label{subsec:passgraph}

The rows in a batch change across ticks, but the core operations remain the same. \emph{PassGraph} captures one CUDA Graph for a single core pass at each supported batch size. It captures the prelude and coda separately so that only requests crossing a token boundary need those operations.

\parabf{Binding rows to histories.}
The graph reads its inputs from fixed device addresses. Before replay, the worker copies the hidden states and token positions into these buffers and selects the page-table row for each request and pass. For example, when the same request advances from its first to its second pass, its token position stays fixed while the page-table row changes. When it starts its next token, the position advances and the row again points to the first pass's history. The graph can follow both transitions without recapture.

\parabf{Selecting a graph.}
With a local core, each GPU selects the smallest captured batch size that accommodates its ready rows. With expert parallelism, the workers select a common size using the largest local batch. This keeps collective operations compatible but leaves unused slots on workers with fewer rows. Balancing the number of passes over a request's lifetime therefore need not balance every individual tick.

For $B$ batch sizes, the captured core graphs contain $B$ copies of the pass computation. Capturing a full token step for each size would instead record $BR$ copies at depth $R$. Replaying the smaller graph requires a launch for each pass. We measure both capture cost and steady-state core replay time in Section~\ref{subsec:eval_ablation}.


\begin{table}[b]
\centering
\caption{Model configurations for the throughput comparison. Layers are listed in prelude/core/coda order. For MoE models, precision denotes expert weight storage. Asterisks mark synthetic weights.}
\label{tab:models}
\footnotesize\setlength{\tabcolsep}{2pt}\renewcommand{\arraystretch}{1.00}

\begin{tabular*}{\linewidth}{@{\extracolsep{\fill}}lccccc@{}}\toprule
Model & Precision & Layers & $R$ & KV heads & Attention\\\midrule
Dory & BF16 & 8/20/8 & 4 & 4 & Hybrid\\
IFM & FP8 & 8/12/8 & 8 & 6 & Full\\
Inkling 2 Mini & NVFP4 & 6/12/6 & 3 & 8 & Hybrid\\
IFM-100B* & FP8 & 8/16/8 & 8 & 4 & Full\\
IFM-300B* & FP8 & 12/12/12 & 8 & 4 & Full\\
\bottomrule\end{tabular*}
\end{table}

\begin{table*}[t]
\centering
\caption{Decode throughput (tokens/s) by batch size $\times$ context length on eight H20s. Bold marks the maximum in each column. $\times$ denotes OOM, N/A an unsupported configuration, and --- an untested case.}
\label{tab:h20_main}
\footnotesize\setlength{\tabcolsep}{1.4pt}\renewcommand{\arraystretch}{1.00}
\begin{tabular*}{\linewidth}{@{\extracolsep{\fill}}l*{9}{c}@{}}
\toprule
&\multicolumn{3}{c}{Dory}&\multicolumn{3}{c}{IFM}&\multicolumn{3}{c}{Inkling 2 Mini}\\
\cmidrule(lr){2-4}\cmidrule(lr){5-7}\cmidrule(lr){8-10}
Strategy & $64\times16$K & $64\times64$K & $32\times128$K & $64\times16$K & $64\times64$K & $32\times128$K & $64\times16$K & $64\times64$K & $64\times128$K\\\midrule
DP & \textbf{3064} & \textbf{1729} & \textbf{901} & \textbf{1557} & $\times$ & $\times$ & 883 & 774 & 690\\
TP & 2203 & $\times$ & $\times$ & N/A & N/A & N/A & 1016 & 867 & 735\\
DP$\times$TP & 2921 & 1709 & 752 & 1540 & \textbf{758} & 331 & 1004 & 871 & 756\\
DP+EP & --- & --- & --- & 1406 & 741 & 323 & \textbf{1115} & \textbf{947} & \textbf{821}\\
Spatial-PP & 1637 & 980 & 505 & 650 & $\times$ & $\times$ & 510 & 414 & $\times$\\
Core-Cyclic-PP & 1418 & $\times$ & $\times$ & 772 & $\times$ & $\times$ & 442 & 368 & $\times$\\
CP & 722 & 245 & 111 & 847 & $\times$ & $\times$ & --- & --- & ---\\
Helix & 653 & 210 & 104 & 864 & 343 & 155 & --- & --- & ---\\
\midrule
State-PP & 2613 & 1582 & 822 & 1449 & 732 & \textbf{341} & 776 & 695 & 630\\
2D Hybrid & 2628 & 1597 & 695 & 1447 & 729 & 321 & 898 & 788 & 696\\
Asym-Core & --- & --- & --- & 1519 & 744 & 333 & 894 & 782 & 672\\
\bottomrule
\end{tabular*}
\end{table*}

\section{Evaluation}
\label{sec:evaluation}

Our evaluation addresses three questions.

\begin{itemize}[leftmargin=*,nosep]
\item How effectively does \sys{} utilize GPU memory while maintaining decoding throughput across different Loop LMs (\S\ref{subsec:eval_offline})?

\item How does depth-visit parallelism scale with context length and recurrence depth (\S\ref{subsec:eval_lifecycle})?

\item How does pass-fungible execution affect latency and load balance under heterogeneous inference budgets (\S\ref{subsec:eval_fungible_online})?

\end{itemize}

We further quantify the overhead of supporting variable recurrence depths in \S\ref{subsec:eval_ablation}.

\subsection{Experimental Setup}
\label{subsec:eval_setup}

\parabf{Testbed.}
We conduct our experiments on a server with eight NVIDIA H20 GPUs interconnected through NVSwitch. Each GPU has 95.1\,GiB of HBM3 memory, with unidirectional peer-to-peer bandwidth of 320.01--329.95\,GB/s in the standalone topology probe. We use PyTorch 2.14, CUDA 13.0, Triton 3.8, and NCCL 2.30.7.

\parabf{Models.}
Table~\ref{tab:models} summarizes the five model configurations used in our evaluation. Dory~\cite{fishman2026dory}, IFM-LoopedLM-MoE (IFM)~\cite{huang2026ifmpartone}, and Inkling 2 Mini~\cite{thinkingmachines2026inkling} cover dense and sparse architectures, recurrence depths from three to eight, and both full and sliding-window attention. We use the IFM Huginn checkpoint \nolinkurl{IFM/LoopedLM-P1-moe-huginn-500b} and quantize its expert weights to FP8. To evaluate larger parameter footprints, we construct two additional MoE configurations following IFM's architecture with approximately 100B and 300B parameters and synthetic weights.

\parabf{Baselines.}
We evaluate data parallelism (DP), tensor parallelism (TP), four-way DP with two-way TP (DP$\times$TP), and expert parallelism with replicated attention (DP+EP). We consider two pipeline baselines, Spatial-PP and Core-Cyclic-PP, which partition the physical stack and the recurrent core, respectively. We additionally evaluate context parallelism (CP), Helix~\cite{bhatia2025helix}, and LoongServe-style elastic sequence parallelism (ESP)~\cite{wu2024loongserve}. All strategies share the same underlying kernel implementations wherever applicable. We introduce the scheduling baselines in \S\ref{subsec:eval_fungible_online}.

\parabf{Implementation and correctness checks.}
\label{sec:implementation}
We implement \sys{} in Python, PyTorch, and Triton~\cite{tillet2019triton}. We use Triton for paged attention during prefill and decoding. Our grouped MoE kernels support BF16, FP8, and NVFP4 weights. Sequence-parallel baselines combine partial attention results using distributed log-sum-exp reductions.

Our tests use small four-pass Dory and IFM models to isolate two sources of error. For placement, we compare a four-stage pipeline with an unpartitioned model on a 96-token prompt in three chunks. We check prefill logits with absolute and relative tolerances of 0.06 and 0.03 and require the first greedy token to match. For batching, we compare one replay containing passes one, three, and four of three different requests with three isolated replays. We check the output vectors with absolute and relative tolerances of 0.02. These tests do not establish full-scale equivalence. In the last recorded 256K run at $R=4$, ESP-InPlace and \sys{} agree on the first two greedy tokens but diverge on the third. In both implementations, a 2,048-token local prefill chunk can overwrite entries in the 1,040-token sliding-window buffer before attention reads them. We report timings without assuming identical outputs.

\parabf{Metrics.}
We report aggregate decoding throughput, peak memory consumption across GPUs, and time per output token (TPOT). For heterogeneous workloads, we additionally measure per-depth latency percentiles and load imbalance, defined as the maximum number of passes executed by a GPU divided by the average across GPUs.

\subsection{Overall Decoding Performance}
\label{subsec:eval_offline}

\begin{figure*}[t]
\centering
\includegraphics[width=\linewidth]{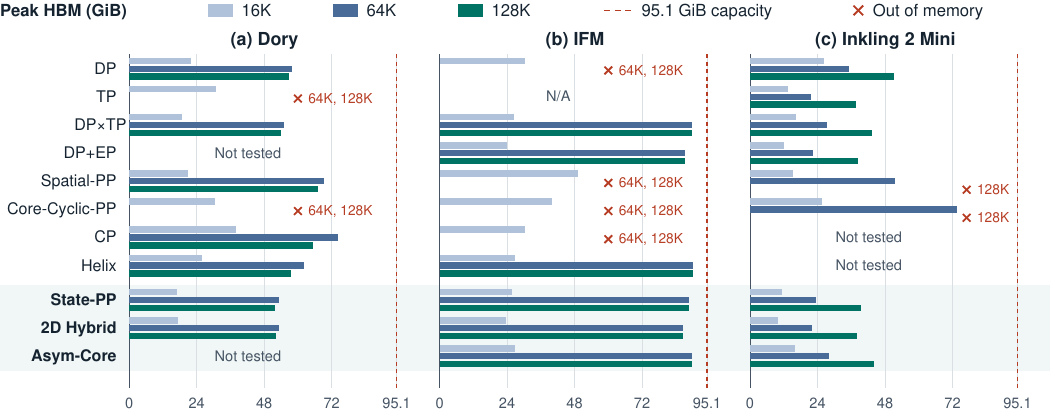}
\caption{Peak memory on the busiest GPU. Bars within each row follow the legend from top to bottom. Batch size is 64 except at 128K on Dory and IFM, where it is 32. Shading marks the three \sys{} placements.}
\label{fig:peak_memory}
\end{figure*}

We first compare decoding throughput and memory consumption under a fixed budget of eight GPUs. We vary context length from 16K to 128K across the three released models. Table~\ref{tab:h20_main} reports throughput and Figure~\ref{fig:peak_memory} shows peak memory. We make three observations.

\parabf{Visit partitioning improves pipeline throughput.}
Across all workloads where Spatial-PP remains feasible, State-PP improves decoding throughput by $1.52$--$2.23\times$. The largest improvement occurs on IFM, whose recurrent core accounts for only 12 of its 28 physical layers but 96 of its 112 layer visits. At 16K context, distributing these visits across GPUs reduces peak memory consumption from 49.4 to 25.8\,GiB and increases throughput from 650 to 1,449 tokens/s. Increasing the context length to 64K exhausts memory under both physical-layer pipelines, whereas State-PP continues to serve the same batch at 732 tokens/s.

\parabf{The benefit of distributing state depends on memory pressure.}
DP achieves the highest throughput on Dory across all three context lengths. State-PP retains 85.3--91.5\% of its throughput while reducing peak memory consumption by 8.3--21.6\%. On IFM, DP becomes infeasible at 64K. At 128K, State-PP achieves 341 tokens/s, exceeding the strongest remaining baseline, DP$\times$TP, by 2.9\%. On Inkling, DP+EP sustains the highest throughput across all three workloads. At 128K, DP+EP and \sys{}'s hybrid placement consume comparable amounts of memory (38.5 and 38.2\,GiB), while DP+EP achieves 18.1\% higher throughput.

\begin{table}[tbp]
\centering
\caption{Synthetic FP8 MoE capacity. Throughput in tokens/s and peak GPU memory in brackets (GiB).}
\label{tab:scale_100b_300b}
\footnotesize\setlength{\tabcolsep}{3pt}\renewcommand{\arraystretch}{1.10}
\begin{tabular*}{\linewidth}{@{\extracolsep{\fill}}lcc@{}}\toprule
Strategy & 100B, $4\times288$K & 300B, $4\times256$K\\\midrule
DP & OOM & OOM\\
TP & OOM & OOM\\
DP$\times$TP & OOM & OOM\\
DP+EP & OOM & OOM\\
Spatial-PP & 28.19 [84.60] & OOM\\
Core-Cyclic-PP & OOM & OOM\\
State-PP & OOM & OOM\\
2D Hybrid & 26.71 [61.63] & 32.13 [78.77]\\
\bottomrule\end{tabular*}
\end{table}

\parabf{Weight sharding extends the capacity of visit partitioning.}
As model size increases, the cost of replicating recurrent weights eventually limits State-PP itself. Table~\ref{tab:scale_100b_300b} evaluates two synthetic MoE configurations with four concurrent long-context requests. On the 100B model, applying expert parallelism within each pipeline stage reduces peak memory consumption by 27.1\% relative to Spatial-PP at a throughput cost of 5.3\%. On the 300B model, all seven alternative configurations exhaust memory. \sys{} partitions the computation into two stages with four-way expert parallelism within each stage, sustaining 32.1 tokens/s at 78.8\,GiB per GPU.

\subsection{Scaling Context Length and Recurrence Depth}
\label{subsec:eval_lifecycle}

\begin{figure*}[tbp]
\centering
\includegraphics[width=\linewidth]{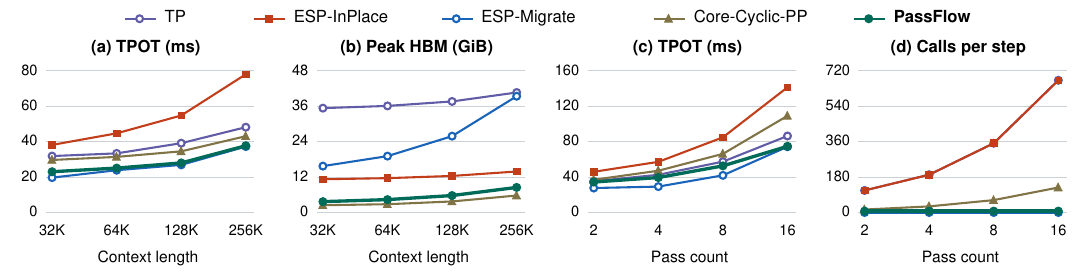}
\caption{Dory on eight H20s. (a,b) Context sweep at $R=4$. (c,d) Independent depth sweep at 64K. Panel (d) counts TP output reductions, ESP-InPlace attention collectives (overlapping curves), and forward pipeline transfers. ESP-Migrate decodes locally.}
\label{fig:lifecycle_esp}
\end{figure*}

We next examine how the two dimensions of inference scaling affect distributed decoding. Increasing context length expands the attention history of each visit, while increasing recurrence depth introduces additional visits to the same physical layers. For both sweeps in Figure~\ref{fig:lifecycle_esp}, we generate 32 tokens per request on eight GPUs and average latency over three runs. Peak memory and communication counts come from the last run. We use depths of 8 and 16 as runtime stress tests.

\parabf{Scaling context length.}
Figure~\ref{fig:lifecycle_esp}(a,b) compares \sys{} with two alternatives for distributing attention state. ESP-InPlace partitions each attention history across GPUs, while ESP-Migrate gathers the distributed histories onto a single GPU before decoding. \sys{} partitions the histories along computational depth and retains their placement throughout the request's lifetime.

At 256K context and $R=4$, \sys{} achieves a TPOT of 37.7\,ms, compared with 78.1\,ms for ESP-InPlace ($2.07\times$ speedup) and 37.3\,ms for ESP-Migrate. Although ESP-Migrate achieves comparable decoding latency, it transfers 23.0\,GiB of KV state before decoding and requires 39.4\,GiB of peak GPU memory. \sys{} achieves similar latency using 8.5\,GiB, reducing peak memory consumption by 78.4\% and eliminating cache migration.

\parabf{Scaling recurrence depth.}
Increasing recurrence depth amplifies the communication cost of distributing each layer's execution. As $R$ increases from 2 to 16, the number of attention collectives per decode step for ESP-InPlace rises from 112 to 672. TP performs as many output reductions, plus two normalization reductions per visit omitted from the plot. Over the same range, Core-Cyclic-PP increases its point-to-point transfers from 15 to 127. \sys{} requires seven forward transfers across eight pipeline stages, independent of recurrence depth (Figure~\ref{fig:lifecycle_esp}c,d).

The distinction becomes particularly important when both dimensions increase. In a separate single run at $R=16$ and 256K context, ESP-Migrate exhausts memory during setup for KV consolidation. ESP-InPlace completes decoding at 261.9\,ms per token, and Core-Cyclic-PP at 159.1\,ms. \sys{} reduces TPOT to 124.1\,ms while keeping peak memory consumption below 20\,GiB per GPU.

\parabf{Prefill.}
At 64K context we sweep prefill chunks from 1K to 16K tokens. The lowest mean time to first token (TTFT) over two trials occurs at 16K for ESP-InPlace and 2K for \sys{}. We use these sizes at all context lengths. At 256K and $R=4$, TTFT is 28.4\,s for ESP-InPlace and 33.6\,s for \sys{}. ESP computes logits at every prompt position, while the pipeline computes them only at the last position. For 32 output tokens, total latency is 30.8\,s for ESP-InPlace and 34.7\,s for \sys{}.

\subsection{Serving Heterogeneous Requests}
\label{subsec:eval_fungible_online}

For the fixed batches, we draw depths of 2, 4, and 16 with probabilities 0.5, 0.3, and 0.2. Independently, we mark each request as long with probability 0.25 and set its depth to 16. The resulting probabilities are 0.375, 0.225, and 0.4. With seed 2026, the counts at these depths are 26, 19, and 19 for Dory and 18, 15, and 15 for IFM. Short contexts span 4K tokens on Dory and 2K on IFM. Long contexts span 32K tokens and use at least four GPUs on Dory and at least two on IFM.

\begin{table}[tbp]
\centering
\caption{Mixed-depth decoding. Latencies are in ms per token. Skew is the maximum-to-mean GPU pass count ratio.}
\label{tab:fungible_and_online}
\footnotesize\setlength{\tabcolsep}{3pt}\renewcommand{\arraystretch}{1.10}
\resizebox{\linewidth}{!}{%
\begin{tabular}{@{}llcccr@{}}\toprule
Model & Policy & $R{=}2$ p50/p95 & $R{=}16$ p50 & Skew & tok/s\\\midrule
Dory & Token-Sync & 223.8/254.1 & 223.1 & 1.06 & 265.3\\
 & Static-Stage & 59.0/69.0 & 218.0 & 2.37 & 248.9\\
 & \sys{} & 38.1/53.0 & 215.1 & 1.04 & 277.4\\\midrule
IFM & Token-Sync & 264.1/276.9 & 264.4 & 1.08 & 179.0\\
 & \sys{} & 59.8/71.5 & 250.0 & 1.24 & 167.6\\
\bottomrule\end{tabular}}
\end{table}

\parabf{Independent request progress.}
We benchmark decoding with a fixed batch and preallocated KV pages, skipping prefill. Each request generates 24 tokens. For each requested depth, we pool the intervals between consecutive tokens of each request. Token-Sync executes all requests at the maximum depth of the batch. Static-Stage allows requests to complete at their specified depths but assigns fixed ranges of passes to GPUs. \sys{} allows requests at different depths to share a batch whenever their attention histories are locally available.

Table~\ref{tab:fungible_and_online} shows that independent request progress substantially reduces latency for shallow requests. On Dory, Static-Stage reduces the median TPOT of two-pass requests from 223.8 to 59.0\,ms. However, GPU~0 executes 3,072 passes, while each of the last six GPUs executes only 912. This imbalance leaves later stages underutilized and reduces aggregate throughput by 6.2\% relative to Token-Sync.

\parabf{Cross-pass batching.}
\sys{} executes the same 10,368 recurrent passes as Static-Stage but distributes them more evenly. Individual GPUs execute between 1,248 and 1,344 passes, reducing load skew from $2.37\times$ to $1.04\times$. This improves throughput by 11.4\% and further reduces the median latency of two-pass requests by 35.3\%. Token-Sync executes 24,576 passes. The 83.0\% reduction in median TPOT for two-pass requests relative to Token-Sync thus includes the benefit of avoiding padded passes.

On IFM, \sys{} reduces the median TPOT of two-pass requests by 77.4\%, with a 6.4\% reduction in aggregate throughput. As shallow requests finish, the remaining requests form progressively smaller batches while continuing to involve all eight GPUs for expert parallelism.

\begin{table}[tbp]
\centering
\caption{Online admission on Dory (80 requests, Round 5). TTFT and TPOT are medians in ms. Stalls count failed placement attempts. $^\dagger$ marks proxy implementations.}
\label{tab:online}
\footnotesize\setlength{\tabcolsep}{3pt}\renewcommand{\arraystretch}{1.10}
\begin{tabular*}{\linewidth}{@{\extracolsep{\fill}}lrrrr@{}}\toprule
Policy & SLO (\%) & TTFT & TPOT & Stalls\\\midrule
TP$^\dagger$ & 0 & 5569.7 & 107.1 & 0\\
DP-FCFS & 15.0 & 3352.6 & 62.9 & 235\\
DP$\times$TP-SRPT$^\dagger$ & 22.5 & 1263.3 & 87.5 & 0\\
KunServe$^\dagger$ & 32.5 & 802.5 & 68.0 & 562\\
Core-Cyclic-PP$^\dagger$ & 86.25 & 308.6 & 58.0 & 230\\
DP-SRPT & 86.25 & 271.9 & 56.1 & 234\\
Soft-Cut & 86.25 & 219.6 & 65.2 & 96\\
\bottomrule\end{tabular*}
\end{table}

\parabf{Online admission.}
We compare two 80-request replays on Dory with 11,132 cache blocks per GPU. The benchmark script specifies 5 requests/s, 512-token prefill chunks, 512-token or 8K prompts, and 48 output tokens. The latency objectives are TTFT at most 2,457.6\,ms and mean TPOT at most 85\,ms per request. DP-FCFS uses arrival order. DP-SRPT and Soft-Cut prioritize shorter requests using the known prompt and output lengths.

The replay differs from Algorithm~\ref{alg:planner}. It reserves pages and sets the cut using the maximum depth configured for the model, regardless of the requested depth. For short requests at half depth, only the coda runs on the second GPU after a split. The replay times GPU steps with synthetic tokens. It runs the coda only for the last prompt position, leaving the preceding coda KV entries unwritten. The daggered baselines in Table~\ref{tab:online} use replicas with added communication or cache capacity to approximate distributed execution.

In Round~5 (Table~\ref{tab:online}), Soft-Cut splits eight requests. The recorded 0.078\,MiB of transfers is consistent with eight coda-only handoffs during prefill. Relative to DP-SRPT, stalls fall from 234 to 96 and median TTFT from 271.9 to 219.6\,ms. Median TPOT rises from 56.1 to 65.2\,ms. Each policy meets both objectives for 69 requests.

The later implementation replaces device synchronization with CUDA events and nonblocking copies for transfers between core passes. Soft-Cut splits nine requests. Stalls fall from 327 to 187 and median TTFT from 295.1 to 236.1\,ms relative to DP-SRPT, but median TPOT rises from 58.3 to 79.2\,ms. Only 48 requests meet both objectives, versus 69 for DP-SRPT. The runs do not isolate the effect of the transfer change.

We also replay three link profiles on the same NVSwitch server. The eight-way profile uses measured step times. The paired-link and PCIe profiles add a delay based on transfer volume and assumed bandwidth.

\subsection{Runtime Overheads}
\label{subsec:eval_ablation}

\begin{table}[tbp]
\centering
\caption{CUDA Graph capture and replay times for the Dory core (ms). Mono. captures all passes together.}
\label{tab:passgraph_vllm}
\footnotesize\setlength{\tabcolsep}{3pt}\renewcommand{\arraystretch}{1.10}
\begin{tabular*}{\linewidth}{@{\extracolsep{\fill}}crrrr@{}}\toprule
&\multicolumn{2}{c}{Capture}&\multicolumn{2}{c}{Core replay}\\
\cmidrule(lr){2-3}\cmidrule(lr){4-5}
$R$ & Mono. & PassGraph & Mono. & PassGraph\\\midrule
2 & 644.5 & 456.0 & 8.53 & 8.43\\
4 & 1059.4 & 456.0 & 16.97 & 16.65\\
8 & 1899.6 & 458.1 & 34.00 & 33.13\\
16 & 3572.5 & 458.5 & 67.87 & 66.20\\
\bottomrule\end{tabular*}
\end{table}

\parabf{Graph capture.}
We compare PassGraph with one CUDA Graph containing all $R$ passes of the recurrent core per batch size. Both use the full Dory architecture with synthetic weights. Capture covers seven batch sizes from 1 to 64. We time core replay at batch size 64, excluding the prelude and coda (Table~\ref{tab:passgraph_vllm}).

Monolithic capture time increases from 644.5\,ms to 3.57\,s as recurrence depth grows. PassGraph reuses one recurrent graph per batch size across passes, keeping capture time within 455.97--458.49\,ms and graph memory consumption within 90--92\,MiB. At $R=16$, PassGraph reduces capture time by a factor of $7.79$. Replaying the graph sixteen times incurs no observable increase in core replay latency in this experiment.

\parabf{Expert communication.}
On IFM, Asym-Core shards the 16 prelude and coda expert layers and keeps the twelve recurrent expert layers local. Relative to DP+EP, this avoids one all-gather and one reduce-scatter per recurrent visit, or $2\times12\times8=192$ collectives per decode step. At 16K context, throughput rises from 1,406 to 1,519 tokens/s and peak memory from 24.1 to 26.7\,GiB.

\section{Related Work}
\label{sec:related}

\parabf{LLM serving systems.}
Orca~\cite{yu2022orca} introduced iteration-level scheduling to accommodate requests with different generation lengths. Subsequent systems improve serving efficiency through chunked prefill (Sarathi-Serve~\cite{agrawal2024sarathi}), computation overlap (NanoFlow~\cite{zhu2025nanoflow}), and prefill-decode disaggregation (Splitwise~\cite{patel2024splitwise} and DistServe~\cite{zhong2024distserve}). Llumnix~\cite{sun2024llumnix} further enables dynamic rescheduling across instances through live request migration. For Loop LMs, recurrence introduces additional scheduling opportunities within each token. Continuous Depth Batching (CDB)~\cite{schwethelm2026cdb} exploits these opportunities by regrouping tokens between recurrent passes, allowing requests with different inference budgets to progress independently. \sys{} extends pass-level scheduling to distributed execution, coordinating batch formation with the placement of each request's attention state.

\parabf{KV cache management.}
PagedAttention~\cite{kwon2023vllm} improves memory utilization through fine-grained allocation of KV cache pages. SGLang~\cite{zheng2024sglang} and related prefix caching systems further reduce redundant computation and storage by sharing attention histories across requests. For Loop LMs, weight sharing introduces another opportunity for cache reuse across recurrent passes. Ladhak et al.~\cite{ladhak2026elastic} propose retaining only the final pass's KV entries, a technique subsequently adopted by Dory~\cite{fishman2026dory} to bound cache consumption independently of recurrence depth. \sys{} addresses the complementary problem of distributing the attention state required by a given caching policy. By assigning cache ownership at the granularity of layer visits, \sys{} preserves per-pass attention histories without requiring them to reside on the same GPU.

\parabf{Parallelism for LLM inference.}
Existing serving systems exploit parallelism along multiple dimensions. Tensor and expert parallelism~\cite{shoeybi2019megatron,deepseekv3_2024} distribute individual layers, while pipeline parallelism partitions the model along its depth. Ring Attention~\cite{liu2024ringattn}, LoongServe~\cite{wu2024loongserve}, and Helix~\cite{bhatia2025helix} further exploit sequence parallelism to accommodate long contexts. Recent work~\cite{hwang2026revisitingpp} revisits pipeline parallelism for LLM serving to improve resource utilization under communication and memory constraints. For depth-recurrent models, Loop-PP~\cite{looppp2026} develops a cyclic pipeline schedule for training that explicitly accounts for repeated visits to the same stage. \sys{} exploits the distinction between physical layers and their logical visits during inference. Selectively replicating recurrent weights allows consecutive visits to be distributed across GPUs without repeatedly traversing the physical pipeline.

\section{Discussion}
\label{sec:discussion}

\parabf{When does replication pay off?}
The cost of replicating a recurrent core depends on its parameter footprint, whereas the memory occupied by its attention histories depends on the workload. This distinction creates a trade-off that changes with context length, concurrency, and recurrence depth. When requests fit comfortably within individual GPUs, local execution avoids communication and often provides the highest throughput. As attention state grows, the fixed cost of additional weight replicas becomes increasingly attractive relative to repeatedly communicating attention results or migrating KV caches. The appropriate placement therefore depends on both the model architecture and the operating point of the serving system.

\parabf{Interaction with KV cache sharing.}
Recent Loop LMs increasingly explore sharing attention state across recurrent passes~\cite{ladhak2026elastic,fishman2026dory,glm54_2026}. Such sharing reduces the memory pressure that motivates distributed execution, but also introduces dependencies between visits. \sys{} accommodates partial sharing by placing visits that access the same cache pages together. More aggressive sharing reduces the number of independently placeable visits and consequently limits the flexibility of depth-visit parallelism. Pass-fungible execution, however, relies on shared computation parameters and remains applicable when multiple passes access a common attention history, provided that their cache dependencies are respected.

\parabf{Adaptive recurrence.}
\sys{} currently assumes that the recurrence depth of a request is available at admission time. This allows the server to determine its state placement before prefill. Models that dynamically determine recurrence depth during execution introduce additional uncertainty in both memory demand and computational load. Pass-level scheduling naturally provides an opportunity to evaluate termination decisions after each pass. Supporting fully adaptive recurrence would additionally require an online state allocation policy that accommodates previously unplanned visits without disrupting existing placements.

\section{Conclusion}
\label{sec:conclusion}

Looped Transformers decouple computational depth from parameter count, creating new opportunities for distributed inference. We presented \sys{}, a serving system that exploits the independence of attention histories across recurrent passes and the sharing of computation parameters between them. Depth-visit parallelism distributes attention state while avoiding repeated pipeline traversals, and pass-fungible execution allows requests at different depths to share computation. Our evaluation demonstrates that these techniques extend the range of model sizes and context lengths that can be served under a fixed GPU memory budget and reduce latency for requests with heterogeneous inference budgets.

\clearpage
\bibliographystyle{ACM-Reference-Format}
\bibliography{refs}
\end{document}